\documentclass[letter,twocolumn]{aa}
\usepackage{graphicx}
\usepackage{txfonts}
\usepackage{amsmath}
\usepackage{booktabs}
\usepackage{placeins}
\usepackage[hidelinks]{hyperref}
\hypersetup{pdfauthor={Hao Wu, Jinhan Guo, Rui Liu, Yang Guo}}
\AddToHookNext{shipout/before}{\advance\hoffset by 3mm}
\begin{document}
\raggedbottom
\nolinenumbers
\title{Unveiling the spatial relationship between hard X-ray footpoint sources and electric currents in solar flares}
\author{Hao Wu\inst{1} \and Jinhan Guo\inst{1}\thanks{Corresponding author: Jinhan Guo, \email{guojinhan@hit.edu.cn}} \and Rui Liu\inst{2} \and Yang Guo\inst{3}}
\authorrunning{Wu et al.}
\titlerunning{Double hard X-ray sources}
\institute{State Key Laboratory of Solar Activity and Space Weather, School of Aerospace, Harbin Institute of Technology, Shenzhen 518055, China
\and CAS Key Laboratory of Geospace Environment, Department of Geophysics and Planetary Sciences, University of Science and Technology of China, 230026, Hefei, People's Republic of China
\and School of Astronomy and Space Science and Key Laboratory of Modern Astronomy and Astrophysics, Nanjing University, Nanjing 210023, China}
\date{}
\abstract{

Hard X-ray (HXR) emission provides a key diagnostic of non-thermal electron acceleration, transport, and precipitation during solar flares. Therefore, understanding the spatial distribution of HXR sources is essential for revealing the acceleration mechanism and transport of electrons during flares. Recent statistical studies have revealed that conjugate HXR footpoint sources are generally asymmetric, with their intensity asymmetry strongly correlated with the ratio of unsigned vertical electric currents at the two footpoints. However, the spatial relationship between electric current systems and HXR sources remains poorly investigated in numerical simulations. To this end, magnetohydrodynamic (MHD) simulations are performed to model the eruption process, coupled with test-particle method based on the guiding-center approximation (GCA) to investigate the associated electron acceleration and transport. The simulation results reproduce double spatially distinct HXR sources, with the stronger and weaker sources nearly co-spatial with the direct-current (DC) and return-current (RC) regions, respectively. Furthermore, the large-scale magnetic fields surrounding the core sunspot are found to be able to enhance the RC and its associated HXR emission, thereby forming double HXR sources. As such, this work establishes a connection between the magnetic configuration, electric-current systems, and HXR sources, revealing the significant role of electric-current systems in determining the acceleration and redistribution of electrons during solar flares.

}
\maketitle
\nolinenumbers

\section{Introduction}

Hard X-ray (HXR) observations reveal where nonthermal electrons release their energy during solar flares and provide constraints on their acceleration and transport \citep{Holman2011,Li2022}. HXR footpoint sources often exhibit asymmetric emission, which may reflect differences in magnetic configurations and electron transport conditions \citep{Jin2007,Zimovets2020,Mirkamalov2026}. Previous statistical studies have revealed a spatial association between HXR sources and enhanced photospheric electric currents \citep{Zimovets2020}. More recently, a strong correlation has been found between the intensity asymmetry of conjugate HXR footpoint sources and the ratio of unsigned vertical electric currents at the two footpoints \citep{Mirkamalov2026}. These results suggest that electric current systems may play an important role in electron acceleration and the spatial distribution of accelerated electrons during solar flares.

Electric current in flares contains both direct-current (DC) and return-current (RC) systems \citep{He2020,Wang2023,Liu2024}, in which the DC is primarily concentrated in the twisted flux rope, whereas the RC flows in the opposite direction in a surrounding region, partially or fully neutralizing the core current \citep{Torok2014, Dalmasse2015}. At flux-rope footpoints, DC is identified with the dominant sign of $J_z/B_z$ and RC with the opposite sign \citep{Wang2023,Liu2024}. The two components therefore have opposite signs of $J_zB_z$, the vertical contribution to the current helicity density $\mathbf J\cdot\mathbf B$. It is expected that intensity and direction of electric current could influence the acceleration and transport of electrons. For example, \citet{Wu2025} showed that electrons accelerated in mini flux ropes with opposite magnetic helicities follow distinct magnetic paths and precipitate into regions of opposite magnetic polarity. This result suggests that the opposing DC and RC structures may provide a magnetic basis for the distributions of HXR footpoint sources.

Additionally, the magnetic configuration affects both the spatial distribution and strength of DC and RC \citep{Torok2014,Dalmasse2015,Guo2026a}. Variations in the large-scale magnetic fields surrounding the core sunspot may modify the current distribution and magnetic connectivity during eruptions, thereby affecting electron precipitation and the resulting HXR emission \citep{Liu2010,Guo2026a}. However, how such variations influence the spatial distribution and relative intensities of HXR sources remains poorly understood.

To address this issue, an MHD model coupled with test-particle calculations is employed to investigate the relationships among (1) magnetic configurations, (2) electric-current systems, and (3) HXR sources. This Letter is organized as follows. Section~\ref{sec:overview} provides a brief overview of the simulations, with the detailed numerical setup described in Appendix~\ref{sec:methods-mhd}. Section~\ref{sec:results} presents the evolution of the 3D magnetic field and compares the spatial distributions of direct currents (DC) and return currents (RC) with those of the associated HXR footpoint sources. Finally, Section~\ref{sec:discussion} summarizes the main findings and discusses their physical implications.

\section{Simulation Overview}
\label{sec:overview}

\begin{figure*}[!htbp]
  \centering
  \includegraphics[width=12 cm]
  {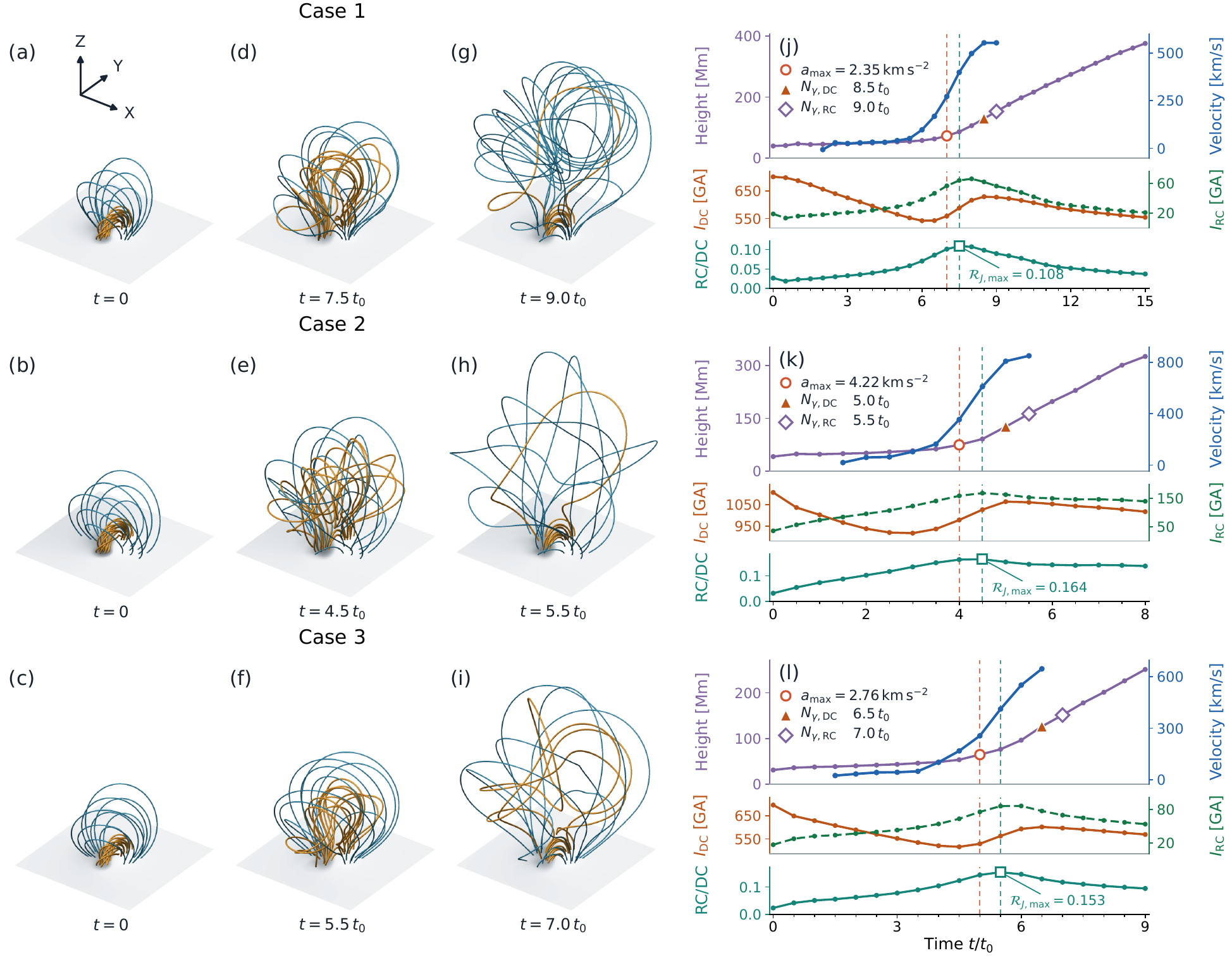}
  \caption{Magnetic-field evolution, eruption kinematics, and bottom-boundary RC/DC current ratios in the three magnetic configurations. Panels (a)--(i) present magnetic field lines at three selected stages over the bottom-plane $B_z$. Gold and blue distinguish two fixed initial footpoint groups. Panels (g)--(i) show the configurations at the peak of $N_{\gamma,\mathrm{RC}}$ in each case, where $N_{\gamma,\mathrm{RC}}$ denotes the photon number above 30~keV integrated over the RC-associated HXR source regions. Panels (j)--(l) show the heights of the flux-rope tops and their velocities, with the peak accelerations annotated. Orange dashed vertical lines mark the acceleration maxima. Open diamonds mark the peak of $N_{\gamma,\mathrm{RC}}$, illustrated by the middle HXR snapshot in Figure~\ref{fig:hxr-comparison} for each case. Filled triangles mark the peak of $N_{\gamma,\mathrm{DC}}$. The middle subpanels show $I_{\mathrm{DC}}$ (solid orange, left axis) and $I_{\mathrm{RC}}$ (dashed green, right axis). The lower subpanels of (j)--(l) show the bottom-plane current ratio $\mathcal R_J=I_{\mathrm{RC}}/I_{\mathrm{DC}}$, where $I_{\mathrm{RC}}$ and $I_{\mathrm{DC}}$ denote the surface integrals of $|J_z|$ over the RC and DC regions of the bottom plane, respectively. Teal dashed vertical lines mark the $\mathcal R_J$ maxima. Appendix~\ref{sec:methods-diagnostics} describes the kinematic and current diagnostics.}
  \label{fig:configuration-current}
\end{figure*}

The basic magnetic configuration adopted in this study is the modified Titov--D\'emoulin (TDm) model \citep{Titov2014}, which consists of a twisted flux rope ($B_{FR}$) and a bipolar potential field ($B_{s1}$) that provides the strapping field required for equilibrium. To investigate the influence of the background magnetic field, we introduce additional external magnetic fields into the TDm model, as illustrated in Figure~\ref{fig:configuration-current}(a)--(c). Case~1 (Figure~\ref{fig:configuration-current}(a)) serves as the reference case, containing only the bipolar potential field  ($B_{s1}$) that provides the external poloidal background field. Case~2 (Figure~\ref{fig:configuration-current}(b)) includes an additional large-scale external poloidal field ($B_{s2}$), whereas Case~3 (Figure~\ref{fig:configuration-current}(c)) introduces an external toroidal field ($B_t$), which is approximately parallel to the initial flux-rope axis near its apex. In terms of the external magnetic field components, Cases~1 and~2 are analogous to the FR-P configuration, while Case~3 corresponds to the FR-PT configuration defined in previous simulations \citep{Guo2026a}. To obtain an approximately force-free configuration, the superposed magnetic fields are relaxed using the magneto-frictional method \citep{Guo2016}. Subsequently, converging flows are imposed at the lower boundary to drive magnetic flux cancellation and trigger the eruption.

For selected frozen MHD snapshots, test electrons are injected into current-sheet regions with initial velocities drawn from an isotropic thermal distribution. Their acceleration and transport are modeled using the guiding-center approximation (GCA) \citep{Northrop1963}. The test electrons are treated as passive particles, with no feedback on the MHD fields. The energies and positions of precipitating electrons are then used to synthesize thick-target HXR footpoint emission \citep{Brown1971}. The synthetic photon counts are accumulated within each independent frozen-snapshot calculation. Further details of the numerical setup and radiation synthesis are provided in Appendices~\ref{sec:methods-mhd} and~\ref{sec:methods-diagnostics}.

\section{Numerical Results}
\label{sec:results}

Figure~\ref{fig:configuration-current} illustrates the eruption processes in the three cases. Panels (a, d, g), (b, e, h), and (c, f, i) show the 3D evolution of the magnetic structures in Cases 1, 2, and 3, respectively. Although the three cases exhibit broadly similar magnetic configurations, notable differences can be identified in the magnetic topology of the erupting flux ropes. In Cases 1 and 2, where the magnetic fields are dominated by the poloidal component, the erupting flux ropes are primarily formed from the pre-eruptive overlying potential field lines due to magnetic reconnection, while most field lines of the pre-existing flux ropes become part of the underlying flare loops. In contrast, in Case 3, where an additional external toroidal magnetic field is introduced, some field lines of the pre-existing flux rope remain within the erupting flux rope throughout its evolution. 

The kinematics of the erupting flux ropes are shown in Figure~\ref{fig:configuration-current}(j)--(l), illustrating the transition of the eruptions from the quasi-static to the impulsive phase. The lower subpanels show the temporal evolution of the electric currents, quantified by the ratio of the integrated RC to DC at the bottom boundary ($\mathcal R_J=I_{\mathrm{RC}}/I_{\mathrm{DC}}$), where $I_{\mathrm{RC}}$ and $I_{\mathrm{DC}}$ are the surface integrals of the magnitude of the normal current density in the RC and DC regions, respectively. In all three cases, $\mathcal R_J$ reaches its maximum approximately $0.5t_0$ after the peak acceleration of the erupting flux rope \footnote{$t_0=85.87$~s is the normalized time unit}. More importantly, the RC/DC ratios $\mathcal R_J$ in Cases 2 and 3 are significantly higher than that in Case 1, implying potential differences in electron acceleration and the resulting HXR emission among the three cases.

To investigate the distribution of accelerated electrons (above 30~keV) precipitating at the bottom boundary, we denote the HXR photon counts in the RC and DC regions as $N_{\gamma,\mathrm{RC}}$ and $N_{\gamma,\mathrm{DC}}$, respectively, and define their ratio as $\mathcal R_\gamma=N_{\gamma,\mathrm{RC}}/N_{\gamma,\mathrm{DC}}$ (see Appendix~\ref{sec:methods-source-regions} for the source classification and integration). It is found that both $N_{\gamma,\mathrm{RC}}$ and $N_{\gamma,\mathrm{DC}}$ reach their maximum after the peak of $\mathcal R_J$, around the time when the flux-rope rise speed reaches a local maximum. This temporal correspondence suggests a close relationship between the flux-rope dynamics and electron acceleration. Furthermore, in all three cases, $N_{\gamma,\mathrm{DC}}$ peaks at the local maximum of $I_{\mathrm{DC}}$ during the eruption, whereas $N_{\gamma,\mathrm{RC}}$ peaks $1.0t_0$ after the maximum of $I_{\mathrm{RC}}$ (Figure~\ref{fig:configuration-current}(j)--(l)). The relative roles of electron acceleration and transport in this temporal offset warrant further investigation.

\begin{figure*}[!htbp]
  \centering
  \includegraphics[width=14 cm]{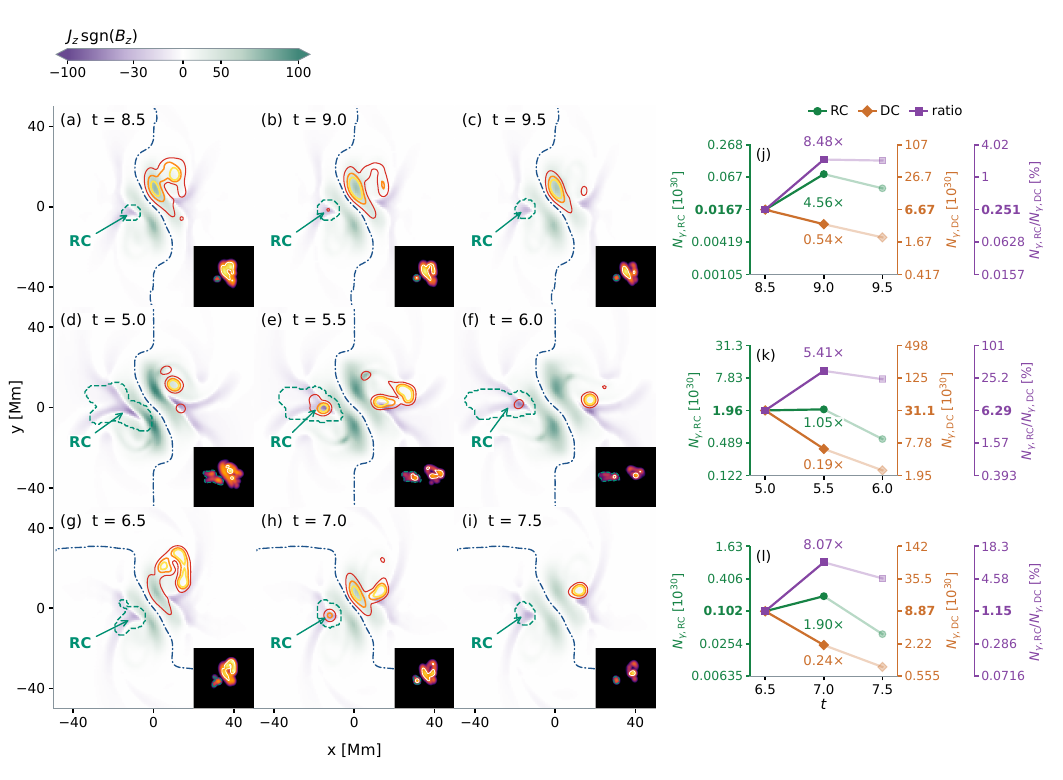}
  \caption{Bottom-boundary currents and synthetic HXR emission above 30~keV for Cases~1--3 (top to bottom). The three consecutive snapshots illustrate the evolution around the common peak time of $N_{\gamma,\mathrm{RC}}$ and $\mathcal R_\gamma$ in each case, shown in the middle column. (a)--(i) Maps of the polarity-adjusted normal current density, $J_z\operatorname{sgn}(B_z)$ (positive for DC and negative for RC), with HXR contours at 10\%, 30\%, and 50\% of the maximum photon number per pixel in each frame, green dashed outlines delimit the RC-associated HXR source regions used for photon-number integration, identified by the segmentation and classification procedure described in Appendix~\ref{sec:methods-source-regions}. The dark blue dash-dotted line marks the polarity inversion line ($B_z=0$). Insets show the photon maps including the same green boundaries and white 10\% contours. (j)--(l) Photon numbers integrated over the RC and DC regions, $N_{\gamma,\mathrm{RC}}$ and $N_{\gamma,\mathrm{DC}}$, respectively, cumulative within each independent frozen-snapshot calculation, and their ratio $\mathcal R_\gamma=N_{\gamma,\mathrm{RC}}/N_{\gamma,\mathrm{DC}}$. Each quantity uses its own logarithmic ordinate, with the same range of factors relative to its first value, labels at the middle points give middle-to-first multipliers.}
  \label{fig:hxr-comparison}
\end{figure*}

To investigate the spatial relationship between HXR sources and electric currents, we show the distributions of RC (purple) and DC (green) regions overlaid on the HXR emission above 30~keV in Figure~\ref{fig:hxr-comparison} \footnote{Due to the limited imaging dynamic range of RHESSI and STIX, HXR sources below $\sim$10\% of the peak intensity may be difficult to distinguish \citep{Hurford2002,Stiefel2023}. We therefore adopt the 10\% contour as an approximate visibility threshold, although instrumental effects and observational noise are not included in our modeling.}. As shown in Figure~\ref{fig:hxr-comparison}(a)--(i), asymmetric conjugate double HXR sources are identified in all three cases, exhibiting close spatial correspondence with the electric current distributions, which is consistent with the observations \citep{Mirkamalov2026}. First, the dominant HXR source is primarily located in the DC region, while the weaker source is associated with the RC region. The two sources are located in regions of opposite magnetic polarities, with the weaker HXR source associated with a smaller unsigned magnetic flux in all three cases. Second, the morphology of the HXR sources differs significantly among the three cases. In Case 1, where the magnetic configuration is constructed from an isolated sunspot field, the HXR emission is dominated by a single strong source, with only weak emission in the RC region. In contrast, in Cases 2 and 3, where additional external magnetic fields are introduced outside the core sunspot, conjugate double HXR sources become more distinguishable, particularly in Case 2, where an additional poloidal magnetic field is included. These differences are consistent with the variations in the $RC/DC$ current ratios shown in Figure~\ref{fig:configuration-current}.

More quantitatively, the RC photon numbers reach 2.13\%, 34.01\%, and 9.24\% of the corresponding DC photon numbers at the peaks of $\mathcal R_\gamma$ in Cases 1, 2, and 3, respectively. The corresponding ratios of unsigned magnetic fluxes between the weaker and stronger HXR sources ($\mathcal R_B$) are 0.157, 0.453, and 0.251, respectively, showing a trend consistent with that of $\mathcal R_\gamma$ among the three cases. Consistently, the HXR contours in Figure~\ref{fig:hxr-comparison}(b), (e), and (h) show that the RC source is visible only at the 10\% level in Case~1, at all three contour levels in Case~2, and at the 10\% and 30\% levels in Case~3. In Cases~1 and~3, the RC source exceeds the 10\% level only in the middle snapshot, whereas in Case~2, a weaker RC source remains visible in the subsequent snapshot. To further quantify the evolution of HXR emission, we compare the RC and DC photon numbers at the peaks of $\mathcal R_\gamma$ with those in the immediately preceding snapshots. In Case~1, $N_{\gamma,\mathrm{RC}}$ increases by a factor of 4.56, while $N_{\gamma,\mathrm{DC}}$ decreases by approximately 46\%, resulting in an 8.48-fold increase in $\mathcal R_\gamma$, primarily driven by RC enhancement. In Case~2, $N_{\gamma,\mathrm{RC}}$ increases by only 5\%, whereas $N_{\gamma,\mathrm{DC}}$ decreases by approximately 81\%, leading to a 5.41-fold increase in $\mathcal R_\gamma$. Similarly, in Case~3, $N_{\gamma,\mathrm{RC}}$ increases by a factor of 1.90, while $N_{\gamma,\mathrm{DC}}$ decreases by approximately 76\%, resulting in an 8.07-fold increase in $\mathcal R_\gamma$. Thus, the increase in $\mathcal R_\gamma$ is primarily driven by RC enhancement in Case~1, whereas DC weakening plays a dominant role in Cases~2 and~3.

These simulation results demonstrate a close spatial relationship between the HXR sources and the electric current system, with the DC and RC regions corresponding to the stronger and weaker HXR sources, respectively. Moreover, the comparison among the three cases suggests that the magnetic configuration plays an important role in determining the $DC/RC$ current distribution, which is closely associated with the morphology and relative intensities of the HXR sources.

\section{Conclusions and discussion}
\label{sec:discussion}

Observations have long revealed that conjugate HXR footpoint sources during solar flares generally exhibit significant intensity asymmetries, with one source being substantially brighter than the other \citep{Goff2004, Jin2007, SaintHilaire2008, Liu2009, Yang2012, Musset2015, Mirkamalov2026}. These observations raise two fundamental questions: (1) What causes the intensity asymmetry of conjugate HXR footpoint sources? (2) How is this asymmetry related to the underlying magnetic configuration?

Regarding the first question, previous observations have provided some insights into the possible physical mechanisms. For example, magnetic mirroring has been widely proposed to explain HXR source asymmetry, as stronger HXR emission is often observed at footpoints with weaker magnetic fields \citep{Jin2007,Yang2012}. However, some observations show the opposite trend \citep{Goff2004}. A detailed study of conjugate HXR footpoints also found that magnetic mirroring alone could not explain the full set of observed asymmetries \citep{Liu2009}. Furthermore, \citet{Musset2015} found a spatial association between HXR sources and enhanced photospheric electric currents. More recently, \citet{Mirkamalov2026} showed a strong correlation between HXR footpoint intensity asymmetry and the asymmetry of unsigned vertical electric currents, implying the role of electric current systems in HXR asymmetry. Our simulations successfully reproduce asymmetric conjugate HXR footpoint sources, and further show that the stronger and weaker HXR sources are primarily co-spatial with the direct-current and return-current regions, respectively. This spatial separation can be understood in terms of the helicity-dependent electron transport reported by \citet{Wu2025}, as the DC and RC regions have opposite current-helicity signs. These results further suggest that the evolving electric current system is closely linked to electron acceleration and transport during solar eruptions, highlighting the potential role of DC/RC current structures in producing asymmetric conjugate HXR sources.

Beyond these spatial differences, the temporal evolution of HXR emission further reveals how the relative intensities of conjugate HXR sources change during eruptions. In particular, the increase in $\mathcal R_\gamma$ is primarily driven by RC enhancement in Case~1, whereas DC weakening dominates in Cases~2 and~3. These results suggest that the weaker RC source can become more distinguishable even without substantial RC enhancement. Therefore, the asymmetry of conjugate HXR sources depends not only on the enhancement of the weaker source but also on the weakening of the dominant source, reflecting the complex relationship between electric current systems and HXR emission.

Regarding the second question, the comparison among the three cases suggests that the surrounding magnetic configuration plays an important role in shaping the electric current distribution, particularly the RC, and consequently the spatial distribution of HXR sources. As shown in Figure~\ref{fig:hxr-comparison}, introducing additional external magnetic fields outside the core sunspot enhances the RC, particularly in Case~2, where an additional poloidal field is included. Correspondingly, the secondary HXR source associated with the RC regions becomes more pronounced. These results establish a close relationship among the magnetic configuration, electric current system, and HXR source distribution, highlighting the important role of the surrounding magnetic fields in shaping asymmetric HXR footpoint emission.
 
\FloatBarrier
\bibliographystyle{aa}
\bibliography{references}
\begin{appendix}
\nolinenumbers
\section{Numerical setup and diagnostic methods}
\label{sec:methods}
\setcounter{figure}{0}
\renewcommand{\thefigure}{\thesection.\arabic{figure}}
\renewcommand{\theHfigure}{\thesection.\arabic{figure}}

\subsection{MHD model}
\label{sec:methods-mhd}

We evolve the three magnetic configurations with resistive MHD, including gravity and field-aligned thermal conduction. The governing equations are

\begin{gather}
\frac{\partial\rho}{\partial t}+\nabla\cdot(\rho\mathbf v) = 0, \\
\frac{\partial(\rho\mathbf v)}{\partial t}+\nabla\cdot(\rho\mathbf{vv}-\mathbf{BB})+\nabla\left(p+\frac{B^2}{2}\right) = \rho\mathbf g, \\
\frac{\partial e_{\mathrm{int}}}{\partial t}+\nabla\cdot(e_{\mathrm{int}}\mathbf v) = -p\nabla\cdot\mathbf v+\eta J^2-\nabla\cdot\mathbf q_{\mathrm c}, \\
\frac{\partial\mathbf B}{\partial t}-\nabla\times(\mathbf v\times\mathbf B) = -\nabla\times(\eta\mathbf J).
\end{gather}

Here, $\rho$, $\mathbf v$, $p$, $e_{\mathrm{int}}$, and $\mathbf B$ denote mass density, velocity, gas pressure, internal-energy density, and magnetic field, respectively. The current density is $\mathbf J=\nabla\times\mathbf B$, with $\nabla\cdot\mathbf B=0$. We use $p=(\gamma-1)e_{\mathrm{int}}$ with $\gamma=5/3$ and uniform resistivity $\eta=5\times10^{-4}$. The conductive heat flux $\mathbf q_{\mathrm c}$ follows the field-aligned Spitzer prescription.

The equations are solved with MPI-AMRVAC \citep{Keppens2023} on the Cartesian domain $[-200,200]\times[-200,200]\times[3,403]$~Mm. We use a $60^3$ base grid and four levels of adaptive mesh refinement (AMR), giving a finest cell width of approximately 0.83~Mm. We adopt the Harten--Lax--van Leer (HLL) flux scheme, the third-order CADA3 limiter, and three-stage Runge--Kutta time integration. MPI-AMRVAC adjusts the time step to satisfy the multidimensional Courant condition (Courant number 0.8) and the diffusive stability limits. During the eruption, the time step is typically of order $10^{-4}t_0$. We use constrained transport to preserve the divergence-free condition $\nabla\cdot\mathbf B=0$.

The normalization uses $L_0=10$~Mm, $n_0=10^9$~cm$^{-3}$, and $T_0=10^6$~K, giving $t_0=85.87$~s. The initial atmosphere is isothermal at $T_0$ and hydrostatically stratified. The vertical gravity is $g_z(z)=-1.7g_\odot[R_\odot/(R_\odot+z)]^2$, where $g_\odot=274$~m~s$^{-2}$ and $R_\odot=695.5$~Mm. The factor of 1.7 reduces the pressure scale height and helps maintain a low plasma $\beta$ in the overlying weak-field regions (see \citealt{Guo2026a} for a similar approach). The initial velocity is zero.

The initial magnetic field combines a TDm-type flux rope \citep{Titov2014} constructed using the regularized Biot--Savart laws (RBSL) \citep{Titov2018} and a bipolar potential background field. Their superposition undergoes magnetofrictional relaxation before MHD evolution \citep{Guo2016}. All cases share a circular axis in the $y$--$z$ plane, with major radius 20~Mm, minor radius 10~Mm, and center depth 10~Mm. The common bipolar potential field supplies the external poloidal field of Case~1. Its sources lie along $x$, with strength $q_0=2\times10^{20}$~G~cm$^2$, half-separation 10~Mm, and depth 10~Mm. Case~2 adds an external poloidal field ($B_{s2}$) with deeper, more widely separated sources along $x$. Case~3 adds an external toroidal field ($B_t$) with sources along $y$, approximately parallel to the initial flux-rope axis near its apex. These directions refer to the local rope axis, whose apex tangent initially points along $y$.

At the lower boundary, density and pressure are held at their initial hydrostatic values. We impose the converging flow $v_x=-v_0\sin(\pi x/L_0)$ within $|x|<L_0$ and $|y|<L_0$, with $v_0=10$~km~s$^{-1}$ and $v_y=v_z=0$. The converging flow continuously drives magnetic flux cancellation at the lower boundary during the eruption phase considered here. Antisymmetric velocity boundary conditions are used at the lower boundary. At the lateral boundaries, density, pressure, and velocity are copied from the interior. The upper boundary uses hydrostatic density and pressure extrapolation and suppresses inward vertical flow. Tangential magnetic components are extrapolated, and the normal component is set to preserve the discrete divergence constraint.

\subsection{Test particles and HXR synthesis}
\label{sec:methods-particles}
\label{sec:methods-test-particles}
\label{sec:methods-hxr}

We initialize $10^5$ test electrons in each frozen MHD snapshot. On the native AMR grid, these electrons initially occupy about $(3\text{--}5)\times10^4$ distinct cells within the current sheets.

We integrate their trajectories using the relativistic GCA and an adaptive Runge--Kutta scheme in MPI-AMRVAC \citep{Northrop1963,Keppens2023}. The electric field acting on the electrons is

\begin{equation}
\mathbf E_{\mathrm p}=-\mathbf v\times\mathbf B+\eta_{\mathrm p}\mathbf J,
\label{eq:particle-electric-field}
\end{equation}

where $\mathbf v$, $\mathbf B$, and $\mathbf J$ are the plasma velocity, magnetic field, and current density. The particle resistivity is $\eta_{\mathrm p}=3\times10^{-6}=6\times10^{-3}\eta$. We use a smaller effective resistivity for particle acceleration because the MHD resistivity does not directly represent dissipation at kinetic scales. The outward-propagating shock driven by the eruption can also satisfy the $|\mathbf J|/|\mathbf B|>1$ criterion. We exclude shock-associated regions from electron injection to isolate the contribution of current-sheet acceleration to the HXR footpoint emission. On a uniform grid, we select the $10^5$ cells with the largest $|\mathbf J|/|\mathbf B|>1$ within current-sheet regions and place one electron at each cell center. The initial velocity combines the local plasma velocity with an isotropic thermal component of speed $v_{\mathrm{th}}=(k_{\mathrm B}T/m_{\mathrm e})^{1/2}$, using the local temperature $T$. Each calculation lasts up to $0.1t_0\simeq8.59$~s. We calculate the thick-target bremsstrahlung emission from electrons that reach the lower boundary within this interval.

We collect electrons crossing the lower boundary at $z=3$~Mm and record their kinetic energies and exit positions $(x,y)$. The kinetic energy is $E_0=(\gamma_{\mathrm e}-1)m_{\mathrm e}c^2$, where $\gamma_{\mathrm e}$ is the electron Lorentz factor. We convert these electrons to footpoint HXR emission using a cold, collisional, fully stopping thick-target model \citep{Brown1971,Holman2011}. The differential photon number per electron is

\begin{equation}
\nu(\epsilon,E_0)=\frac{1}{K_{\mathrm c}}\int_\epsilon^{E_0} E Q_{\mathrm{eff}}(\epsilon,E)\,\mathrm dE,
\label{eq:hxr-single-electron}
\end{equation}

for $0<\epsilon<E_0$, and zero otherwise. Here, $\epsilon$ is photon energy and $K_{\mathrm c}=2\pi e_{\mathrm{el}}^4\Lambda$ is the collisional stopping coefficient, with electron charge magnitude $e_{\mathrm{el}}$ and Coulomb logarithm $\Lambda=20$. The effective electron--ion cross section $Q_{\mathrm{eff}}$ uses the unscreened relativistic Bethe--Heitler form with the Elwert correction \citep{Koch1959}. We adopt a fully ionized H/He target with $n_{\mathrm{He}}/n_{\mathrm H}=0.1$. This gives $n_{\mathrm e}/n_{\mathrm H}=1.2$ and a composition factor of $7/6$ multiplying the electron--proton cross section. The effective low-energy cutoff for the precipitating electrons is 30~keV, since only electrons with $E_0>30$~keV can produce photons above this energy. This choice retains sufficient photon statistics to identify the weaker HXR source.

\subsection{Kinematic, current, and source diagnostics}
\label{sec:methods-diagnostics}
\label{sec:methods-kinematics}
\label{sec:methods-current}
\label{sec:methods-source-regions}

\begin{figure}[!htbp]
  \centering
  \includegraphics[width=\columnwidth]{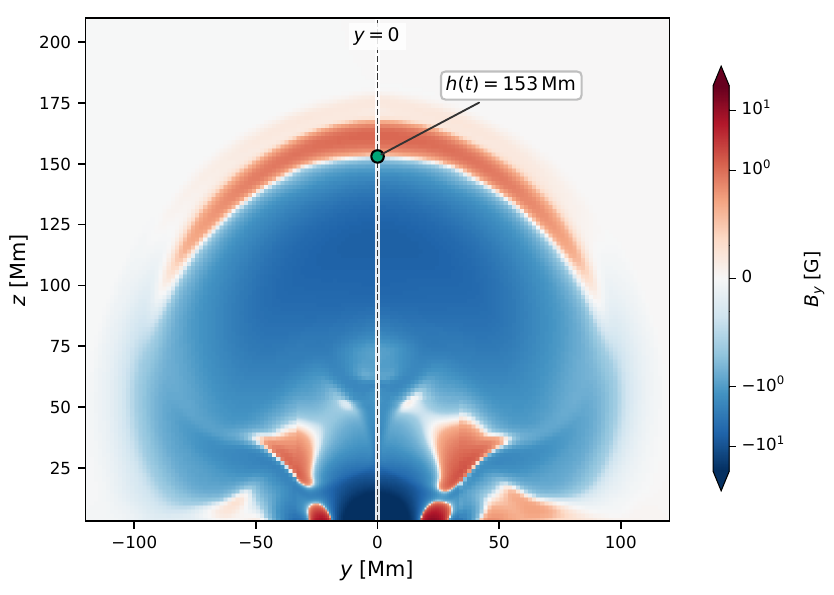}
  \caption{Height diagnostic for Case~1 at $t/t_0=9.0$: central $B_y$ slice with the $y=0$ sampling line and tracked height $h(t)$.}
  \label{fig:appendix-height}
\end{figure}

To quantify the eruption kinematics in Figure~\ref{fig:configuration-current}, we track the $B_y$ sign boundary along the vertical line $x=y=0$, matching the adjacent sign regions between successive snapshots. The height $h(t)$ is the midpoint between the two samples bracketing this sign change, as illustrated in Figure~\ref{fig:appendix-height}. At each snapshot time, we fit a cubic polynomial to the nearest seven height measurements and evaluate its first and second time derivatives to obtain the velocity and acceleration of the tracked magnetic feature. The fit uses a centered window where possible and an asymmetric window near the ends of the time series.

\begin{figure}[!htbp]
  \centering
  \includegraphics[width=\columnwidth]{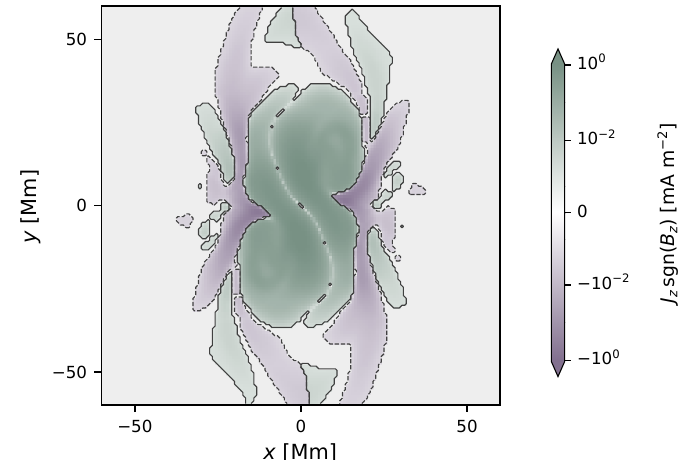}
  \caption{Bottom-plane polarity-adjusted current density $J_z\operatorname{sgn}(B_z)$ for Case~1 at $t/t_0=9.0$. Dashed and solid outlines delimit RC and DC regions, respectively, retaining $|J_z|\geq0.1$.}
  \label{fig:appendix-current}
\end{figure}

At the bottom plane, RC and DC regions are defined by $J_zB_z<0$ and $J_zB_z>0$, respectively, retaining only pixels with $|J_z|\geq0.1$. Figure~\ref{fig:appendix-current} illustrates this classification for Case~1. We integrate $|J_z|$ over these regions across both magnetic polarities to obtain $I_{\mathrm{RC}}$, $I_{\mathrm{DC}}$, and their ratio $\mathcal R_J$. These integrals cover the full bottom plane rather than only the HXR source regions.

To identify HXR source regions, we smooth the photon-number maps with a Gaussian kernel of standard deviation two pixels, preserving the total photon number. We apply the same two empirically chosen thresholds to all nine maps. The lower threshold ($3\times10^{25}$ photons per pixel) delineates the sources, including faint emission at their edges. The higher threshold ($10^{26}$ photons per pixel) distinguishes the bright cores of overlapping sources while retaining the weaker core in each map. At each level, we group pixels at or above the threshold if they share an edge or a corner. We require a peak of at least three times the threshold and a minimum area of 13 pixels, approximately the area of a circle with a radius equal to the smoothing width. We use the bright cores as markers for watershed segmentation to separate overlapping sources.

Since electron acceleration and transport depend on the three-dimensional electromagnetic field and $J_zB_z$ represents only the vertical contribution to the current helicity density, a single HXR source may span both RC and DC regions. We classify a source or bright core as RC-associated or DC-associated if more than 75\% of its photons fall in the corresponding region. The green dashed contours in Figure~\ref{fig:hxr-comparison} trace the full extent of the RC-associated HXR sources and may therefore enclose pixels in DC regions. Photon numbers are integrated over the classified regions using the unsmoothed maps, including emission below the displayed contour levels. Regions that satisfy neither classification criterion remain unclassified.
\end{appendix}
\end{document}